\documentclass{midl} 

\usepackage{booktabs} 
\usepackage{caption}  
\usepackage{placeins}
\usepackage{float}
\usepackage{needspace}

\newlength{\tablerowgap}
\newcommand{\affilmark}[1]{\ensuremath{^{#1}}}
\newcommand{\ucalgary}{University of Calgary, Calgary, Alberta}

\newcommand{\meanstd}[2]{\ensuremath{#1 \pm #2}}
\newcommand{\inlinediffci}[3]{($\Delta = #1$; 90\% CI $#2$ to $#3$)}
\newcommand{\mL}[1]{#1~\textup{mL}}
\newcommand{\mm}[1]{#1~\textup{mm}}

\newcommand{\stackcell}[2]{\begin{tabular}[c]{@{}c@{}}#1\\#2\end{tabular}}
\newcommand{\diffci}[3]{\stackcell{$#1$}{($#2$ to $#3$)}}
\newcommand{\modalitysplit}[3]{#1 (#2 / #3)}

\newcommand{\midlfigure}[4][\linewidth]{%
  \begin{figure}[!htbp]
    \floatconts
      {#2}%
      {\caption{#3}}%
      {\includegraphics[width=#1,height=0.52\textheight,keepaspectratio]{#4}}
  \end{figure}%
}

\makeatletter
\newcommand\blfootnote[1]{%
  \begingroup
  \renewcommand\@makefntext[1]{\noindent ##1}%
  \footnotetext{#1}%
  \endgroup
}
\makeatother

\hypersetup{urlcolor=blue} 

\jmlrvolume{-- Under Review}
\jmlryear{2027}
\jmlrworkshop{Full Paper -- MIDL 2027 submission}
\editors{Under Review for MIDL 2027}

\title[HT Segmentation]{Haemorrhagic Transformation Segmentation Under Multicentre Heterogeneity in the ESCAPE-NA1 Trial}

\midlauthor{%
  \Name{Yassien Tawfik\nametag{\affilmark{1,2}}}   \orcid{0009-0007-6666-7624} \Email{yassien.tawfik@ucalgary.ca}\\
  \Name{Brooke Kindleman\nametag{\affilmark{1,2}}} \orcid{0009-0006-8649-6685} \Email{brooke.kindleman@ucalgary.ca}\\
  \Name{Mariana Bento\nametag{\affilmark{1,2}}}    \orcid{0000-0001-5125-0294} \Email{mariana.pinheirobent@ucalgary.ca}\\
  \Name{Johanna Ospel\nametag{\affilmark{2,3,\dagger}}}    \orcid{0000-0003-0029-6764} \Email{johanna.ospel@ucalgary.ca}\\
  \Name{Roberto Souza\nametag{\affilmark{2,4,\dagger}}}    \orcid{0000-0001-7824-5217} \Email{roberto.souza2@ucalgary.ca}\\
  \addr \affilmark{1} Department of Biomedical Engineering, \ucalgary\\
  \addr \affilmark{2} Hotchkiss Brain Institute, \ucalgary\\
  \addr \affilmark{3} Department of Clinical Neurosciences, \ucalgary\\
  \addr \affilmark{4} Department of Electrical and Software Engineering, \ucalgary\\
  \addr \affilmark{\dagger} Co-senior authors
}

\begin{document}

\maketitle

\begin{abstract}
Haemorrhagic transformation (HT) following endovascular treatment for ischaemic stroke is typically assessed using computed tomography (CT) or magnetic resonance imaging (MRI) approximately 24 hours post-treatment, but manual lesion outlining is time-consuming. We evaluated automated HT segmentation using data from 344 ESCAPE-NA1 trial patients with HT across 44 hospitals in eight countries (203 non-contrast CT and 141 MRI scans; five scanner manufacturers), reflecting real-world imaging variability. Five architectures were compared on a single fold of 69 test patients. The highest-ranking, residual-encoder nnU-Net (ResEnc L), was then evaluated alongside a standard nnU-Net using conventional five-fold cross-validation and hospital-grouped internal-external cross-validation. All models were trained jointly on CT and MRI. In conventional cross-validation, ResEnc L improved the mean Dice similarity coefficient from 0.666 to 0.693 (90\% CI for the paired difference: 0.020--0.034), with consistent gains on CT and MRI. At hospitals unseen during training, mean Dice was 0.667 (nnU-Net) and 0.688 (ResEnc L). The Dice improvement mainly reflected fewer false positives but came with greater systematic volume underestimation. Haemorrhagic infarction type 1 (HI-1) was the most challenging subtype, accounting for all zero-overlap predictions under conventional cross-validation (9 and 8 of 111 HI-1 cases for nnU-Net and ResEnc L, respectively). Both models missed approximately 80\% of haemorrhagic components smaller than \mL{0.1}. Both architectures showed limited degradation at unseen hospitals within the trial cohort, with ResEnc L providing a modest but consistent improvement. These exploratory findings support automated HT segmentation across diverse clinical settings while highlighting persistent challenges with HI-1. 
\end{abstract}


\begingroup
\renewcommand{\thefootnote}{}
\blfootnote{Code is available at \url{https://github.com/YassienTawfikk/Escape-NA1-HT}.}
\endgroup
\section{Introduction}

Haemorrhagic transformation (HT) is bleeding into infarcted brain tissue after ischaemic stroke, associated with blood--brain barrier disruption and reperfusion injury. Patients undergoing reperfusion therapies, such as intravenous thrombolysis or endovascular thrombectomy, are at particularly high risk of HT. HT ranges from haemorrhagic infarction (HI), characterized by petechial bleeding without mass effect, to parenchymal haematoma (PH) with mass effect, each comprising two subtypes (HI-1, HI-2, PH-1, PH-2). While petechial HT is often asymptomatic, parenchymal haematomas are associated with neurological deterioration, and symptomatic HT with mortality \citep{hong2021ht}. HT is assessed on follow-up non-contrast CT or MRI, appearing hyperdense on CT and hypointense on gradient-echo MRI \citep{kindleman2026thesis} (\figureref{fig:appearance}).

\midlfigure[0.75\linewidth]{fig:appearance}{%
  Haemorrhagic transformation in two patients from the cohort, on follow-up non-contrast CT (left) and gradient-echo MRI (right). Insets show the manually outlined reference mask (red).%
}{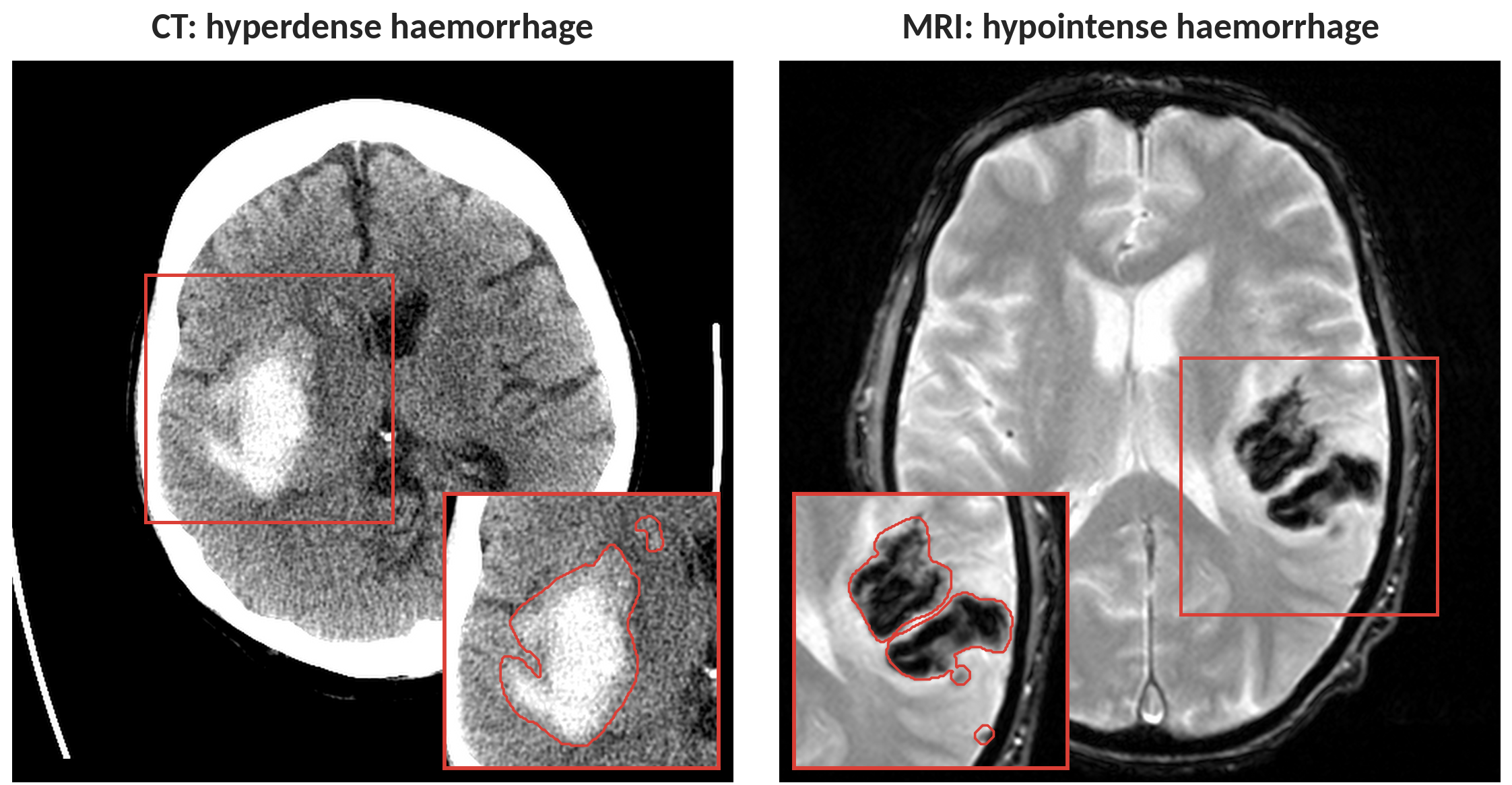}

The Heidelberg Bleeding Classification relies on visual assessment rather than direct volumetric quantification \citep{vonkummer2015}. In ESCAPE-NA1, increasing radiological haemorrhage severity was associated with poorer clinical outcomes \citep{ospel2021}. In the MR CLEAN trial, larger haemorrhage volumes were associated with worse functional outcomes at 90 days, although this association was independent of total stroke lesion volume only for PH-2 \citep{vankranendonk2020}. However, manual outlining is time-consuming (15--20 minutes per scan), observer-dependent \citep{kuang2019} and not routinely performed \citep{kindleman2026thesis}, motivating automated segmentation.

HT segmentation is challenging due to heterogeneous haemorrhage size, location and morphology, alongside contrast staining, partial-volume effects, calcification and motion \citep{sun2024ht}. Petechial haemorrhages are particularly small \citep{vankranendonk2020}. Multicentre imaging introduces further variability in scanners, acquisition protocols and modalities.

Earlier ESCAPE-NA1 work demonstrated joint CT and MRI segmentation using nnU-Net in 227 patients, with a single held-out test set of 59 \citep{kindleman2026thesis}. Whether alternative configurations improve performance across heterogeneous acquisitions, whether these improvements persist at unseen hospitals and how they affect small-component detection and volume estimation remain insufficiently characterized.

This study evaluates HT segmentation using CT and MRI from 344 patients across 44 hospitals in eight countries in the ESCAPE-NA1 trial. Five configurations are investigated: nnU-Net, ResEnc L and ResEnc XL \citep{isensee2024revisited}, Attention U-Net \citep{oktay2018attention}, and MedNeXt-L \citep{roy2023mednext}, all trained jointly on CT and MRI. Three sequential exploratory studies examine configuration performance (Study~1), comparative performance and error profiles (Study~2), and generalization to unseen hospitals (Study~3). Complementary analyses of HT subtype, haemorrhage characteristics, component detection and volume agreement assess the suitability of automated HT segmentation for expert-supervised annotation assistance.


\section{Related Work}

Existing HT segmentation approaches have predominantly focused on follow-up non-contrast CT. \citet{kuang2019,kuang2020gan} developed semi-automatic CNN-based and fully automatic generative adversarial network approaches for infarct and haemorrhage segmentation. \citet{vanvoorst2022} reported limited HT performance using unsupervised segmentation (median Dice 0.02), while \citet{sun2024ht} proposed adaptive thresholding requiring user-defined regions. Previous ESCAPE-NA1 work compared joint CT and MRI training with modality-specific nnU-Net models \citep{kindleman2026thesis}. Differences in imaging modalities, cohort composition and annotation protocols limit direct comparisons across studies.

nnU-Net automatically configures preprocessing, architecture and training according to dataset characteristics, providing a strong segmentation baseline \citep{isensee2021nnunet}. Alternative architectures incorporate attention mechanisms \citep{oktay2018attention} or transformer-inspired convolutional blocks \citep{roy2023mednext}. Nevertheless, appropriately configured and scaled convolutional U-Nets remain competitive with more recent architectures \citep{isensee2024revisited}.

Institutional differences in imaging acquisitions and patient populations may limit generalization. Unlike conventional patient-level cross-validation, internal--external cross-validation evaluates performance across held-out clusters within multicentre datasets \citep{takada2021internal}.

Segmentation evaluation should reflect target characteristics and intended clinical applications \citep{maierhein2024metrics}. For HT, aggregate Dice may obscure missed small haemorrhagic components and systematic volume bias, motivating complementary analyses of component detection, delineation errors and volume agreement.

\section{Methods}

\subsection{Study Cohort and Imaging Characteristics}

ESCAPE-NA1 (NCT02930018) was a multicentre randomized controlled trial evaluating nerinetide in adults undergoing endovascular thrombectomy within 12 hours of acute ischaemic stroke due to large vessel occlusion \citep{hill2020escape}. Of 1,097 ESCAPE-NA1 patients with available clinical records, 344 with HT identified at the 24-hour core-laboratory assessment and usable imaging with corresponding reference annotations were included, representing 44 hospitals across eight countries. Median age was 70.4 years (IQR: 61.0--79.5), and 47\% were female.

The cohort comprised 203 non-contrast CT and 141 MRI scans (90 GRE, 47 SWI, two perfusion, one DWI and one EPI) from five scanner manufacturers (Siemens, GE, Toshiba/Canon, Philips and NeuroLogica). One scan per patient was included: 309 designated 24-hour acquisitions and 35 follow-up acquisitions, with exact acquisition times unavailable.

\subsection{Reference Annotations and Data Preprocessing}

Reference haemorrhages were manually outlined slice by slice in ITK-SNAP (v3.8.0) by a neuroradiologist (J.O.) specializing in stroke imaging and experienced in HT assessment. A senior neuroradiologist with over 20 years of experience reviewed ambiguous cases without independent outlining. Curated annotations were represented as binary masks.

CT intensities were clipped to $[-20,120]$~HU and z-score standardized using statistics from voxels originally within this interval. MRI foreground voxels were identified using an Otsu threshold estimated from a subsampled, percentile-clipped image. MRI intensities were clipped at the foreground 99.5th percentile and standardized using foreground mean and standard deviation. Each scan was normalized independently, without using reference annotations.

Model-specific plans and preprocessing configurations were generated independently for each cross-validation round using only training and validation patients. Target in-plane spacing was $0.469 \times 0.469$~mm, with through-plane spacing ranging from $2.00$ to $2.50$~mm. Patch dimensions varied by configuration and round. In-plane resampling used cubic spline interpolation for images and per-label linear interpolation with maximum-value label assignment for training masks. Both used nearest-neighbour interpolation through-plane. The built-in nnU-Net intensity normalization was disabled.

\subsection{Segmentation Architectures and Training}

Five segmentation configurations were evaluated: nnU-Net, ResEnc L, ResEnc XL \citep{isensee2024revisited}, Attention U-Net \citep{oktay2018attention} and MedNeXt-L \citep{roy2023mednext}. ResEnc L and ResEnc XL differed in input patch size but shared the same network architecture. Attention U-Net used MONAI 1.5.2, while MedNeXt-L used the authors' implementation with a kernel size of three. All configurations used stochastic gradient descent (SGD) except MedNeXt-L, which used AdamW. Further details are provided in Appendix~\ref{app:configurations}.

All configurations used combined Dice and cross-entropy loss, polynomial learning-rate decay (exponent 0.9), 250 training and 50 validation iterations per epoch, and nnU-Net's augmentation pipeline with configuration-specific patch-dependent settings. Mixed-precision training used FP16 except for MedNeXt-L (BF16). Comparisons evaluated complete segmentation configurations rather than isolated architectural modifications. Training seeds were not fixed. To assess stochastic training variability, nnU-Net was independently retrained for 250 epochs on the first patient-level fold with identical partitions and configuration but different random initialization and sampling.

Experiments used nnU-Net v2 (2.5.1), PyTorch 2.5.1 and Python 3.12 on the University of Calgary's Advanced Research Computing (ARC) cluster. Each run used one NVIDIA GPU (A100, H100, H200 NVL or L40S). Per-fold wall-clock training times included data loading, checkpoint saving and final validation but excluded preprocessing and test inference.

Validation was used only for training monitoring, with final-checkpoint inference specified in advance. Sliding-window inference used a tile step size of 0.5, Gaussian weighting and mirroring-based test-time augmentation, without postprocessing.

\subsection{Experimental Design}

\figureref{fig:experimental_design} summarizes the three studies. All configurations were trained jointly on CT and MRI for binary HT segmentation. Approximately 10\% of non-test patients per round were reserved for validation using patient-level sampling with the same grouping criteria as fold construction.

\midlfigure[\linewidth]{fig:experimental_design}{%
  Overview of the experimental design. Dark and light grey cells represent test and training/validation partitions, respectively. NA: North America.%
}{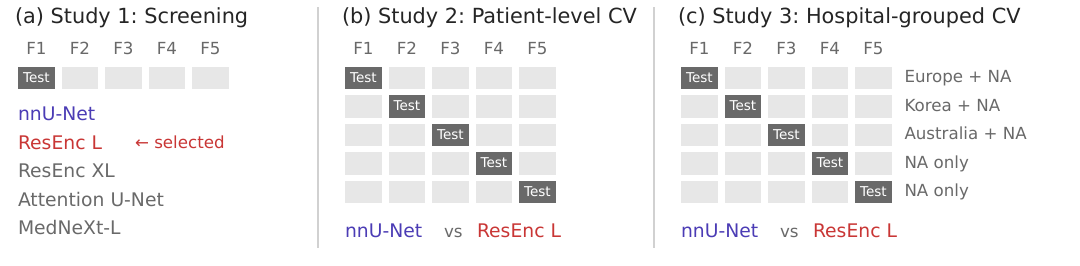}

For Studies~1 and~2, five patient-level folds (68--69 patients each; seed 620) were constructed to balance scan type, HT type and reference haemorrhage volume. Patients were stratified by scan type and HT type; within each group, patients were ordered by reference volume and distributed across folds in blocks of five, irrespective of hospital membership.

Study~1 compared all five configurations on the first fold (69 test patients: 40 CT and 29 MRI), independently training each from scratch for 250 and 1,000 epochs using identical partitions. Configuration selection for subsequent evaluation was based on mean patient-level Dice.

Study~2 compared nnU-Net and ResEnc L at 250 epochs using patient-level five-fold cross-validation, yielding one out-of-fold prediction per patient per configuration. The corresponding Study~1 models were reused for the first round. A sensitivity analysis excluded the Study~1 selection fold ($n = 275$ remaining); because this fold informed configuration selection, the analysis was not an independent confirmation.

Designed following Study~2, Study~3 evaluated both configurations at 250 epochs using five-fold hospital-grouped internal--external cross-validation. Patients were grouped by trial site identifier. Europe, Korea and Australia were assigned to separate folds to evaluate performance in regions absent from training. North American hospitals were distributed across all five folds using iterated local search (seed 620), minimizing imbalances across the same groups, modality-specific haemorrhage volume tertiles and fold sizes. Folds contained 67--71 patients and 5--12 hospitals each.

Study~3 partitions were finalized before training all ten models from scratch using Study~2 configurations. Test hospitals were excluded from both training and validation, although training and validation could share hospitals. Patient and hospital separation were verified programmatically; each patient was evaluated once per configuration. Regional mean performance was interpreted descriptively.

\subsection{Segmentation and Error Analysis}

Dice, precision and sensitivity were calculated from voxel counts, without smoothing, on the exported 3D acquisition grid and averaged across patients. Prediction logits were resampled before label assignment; reference masks remained unresampled. Empty predictions received zero Dice and sensitivity and were excluded from precision calculations. Haemorrhage volumes were calculated by multiplying foreground voxel counts by the absolute determinant of the original affine.

Reference ($R$) and predicted ($P$) masks were independently labelled using 26-connectivity. Lost Dice ($1-\mathrm{Dice}$) was decomposed as

\begin{equation}
  1 - \mathrm{Dice} =
  \frac{FN_{\mathrm{missed}} + FN_{\mathrm{under}} + FP_{\mathrm{false}} + FP_{\mathrm{over}}}{|R| + |P|}.
  \label{eq:diceloss}
\end{equation}

$FN_{\mathrm{missed}}$ and $FP_{\mathrm{false}}$ count voxels in reference and predicted components without overlap, respectively. Remaining false-negative ($FN_{\mathrm{under}}$) and false-positive ($FP_{\mathrm{over}}$) voxels represent undersegmentation and oversegmentation. Contributions were averaged across patients.

Delineation errors were further assessed using slice-wise Euclidean distance maps with physical in-plane spacing. Component detection required at least one overlapping voxel and was stratified by reference component volume. Volume--Dice associations were assessed using Spearman's rank correlation and locally weighted smoothing.

Volume agreement was assessed using signed and absolute volume errors and log-transformed Bland--Altman analysis. Further evaluation details are provided in Appendix~\ref{app:evaluation}.

A post hoc sensitivity analysis of subtype-specific findings restricted Study~2 to the 309 designated 24-hour acquisitions without retraining.

\subsection{Statistical Analysis}

Paired configuration comparisons used percentile bootstrap confidence intervals (CIs; 10,000 resamples), with patient-level resampling for Dice, hospital-level resampling for equally weighted hospital comparisons and patient-clustered resampling for component detection.

Configuration comparisons used the 90\% confidence level prespecified for an initially planned equivalence analysis; no equivalence conclusions were drawn. Intervals are nominal, unadjusted for multiple comparisons or configuration selection, and conditional on the evaluated predictions.

Paired Dice changes from Study~2 to Study~3 were evaluated using patient-level and hospital-clustered 95\% percentile bootstrap CIs (10,000 resamples). The clustered bootstrap resampled hospitals and pooled their patients to estimate patient-weighted mean changes.

Exploratory linear regression of Study~2 Dice examined subtype associations before and after adjustment for haemorrhage and imaging characteristics, with hospital-clustered 95\% CIs (Appendix~\ref{app:regression}). All analyses were interpreted descriptively.

\section{Results}

\subsection{Study 1: Exploratory Architecture Screening}

After 1,000 epochs on fold 1, mean Dice ranged from 0.699 to 0.711, with ResEnc L ranking highest (\tableref{tab:study1}). All 90\% CIs for paired differences relative to nnU-Net included zero.

\begin{table}[htbp]
  \floatconts
    {tab:study1}%
    {\caption{%
      Study 1: segmentation configuration performance after 1,000 epochs on fold 1 (69 patients: 40 CT, 29 MRI). Dice is reported as mean $\pm$ SD across patients. Paired Dice differences relative to nnU-Net are reported with 90\% percentile bootstrap confidence intervals. Precision and sensitivity are averaged across patients.%
    }}%
    {%
      \begin{tabular}{lcccc}
        \toprule
        Network         & Dice                   & \stackcell{Difference}{(90\% interval)} & Precision & Sensitivity \\
        \midrule
        nnU-Net         & \meanstd{0.705}{0.180} & --                                      & 0.758     & 0.705       \\
        \addlinespace[\tablerowgap]
        ResEnc L        & \meanstd{0.711}{0.174} & \diffci{+0.006}{-0.004}{+0.016}         & 0.785     & 0.692       \\
        \addlinespace[\tablerowgap]
        ResEnc XL       & \meanstd{0.702}{0.174} & \diffci{-0.003}{-0.012}{+0.007}         & 0.784     & 0.681       \\
        \addlinespace[\tablerowgap]
        Attention U-Net & \meanstd{0.700}{0.181} & \diffci{-0.005}{-0.015}{+0.005}         & 0.757     & 0.701       \\
        \addlinespace[\tablerowgap]
        MedNeXt-L       & \meanstd{0.699}{0.192} & \diffci{-0.006}{-0.013}{+0.002}         & 0.776     & 0.682       \\
        \bottomrule
      \end{tabular}%
    }
\end{table}

Relative to nnU-Net, ResEnc L, ResEnc XL and MedNeXt-L achieved higher precision but lower sensitivity. All configurations achieved lower mean Dice on CT (0.668--0.685) than on MRI (0.725--0.746).

Increasing training from 250 to 1,000 epochs changed mean Dice by less than 0.01 for all configurations except Attention U-Net (0.633 to 0.700; Appendix~\ref{app:study1}). ResEnc L ranked highest at both training durations and was selected for further evaluation. Given the limited change with extended training for nnU-Net and ResEnc L, Study~2 compared both configurations at 250 epochs.

Independent nnU-Net retraining yielded a paired Dice difference of $-0.004$ (90\% CI: $-0.010$ to $+0.003$), a precision difference of $+0.002$ and a sensitivity difference of $-0.012$ (90\% CI: $-0.027$ to $-0.001$).

\subsection{Study 2: ResEnc L vs nnU-Net Across Five Folds}

ResEnc L achieved higher mean Dice across all five patient-level test folds, with paired differences ranging from $+0.015$ to $+0.043$ and all nominal 90\% CIs above zero (Appendix~\ref{app:study2dice}).

Across all 344 patients, mean Dice increased from \meanstd{0.666}{0.228} to \meanstd{0.693}{0.210} \inlinediffci{+0.027}{+0.020}{+0.034}, with similar improvements on CT (0.636 to 0.664; \inlinediffci{+0.028}{+0.018}{+0.038}) and MRI (0.708 to 0.734; \inlinediffci{+0.026}{+0.015}{+0.037}). Excluding the configuration selection fold ($n = 275$) yielded an improvement from 0.658 to 0.687 \inlinediffci{+0.030}{+0.021}{+0.038}.

Delineation errors accounted for approximately two-thirds of nnU-Net's lost Dice, with 46\% of these errors occurring within \mm{1} of the reference boundary in-plane. ResEnc L reduced mean Dice loss primarily through reduced false-positive segmentation, despite increased undersegmentation (\figureref{fig:study2lost}). Representative error categories are illustrated in Appendix~\ref{app:suppfigures}.

\midlfigure[\linewidth]{fig:study2lost}{%
  Decomposition of mean patient-level lost Dice ($1 - \text{Dice}$) for nnU-Net and ResEnc L under patient-level five-fold cross-validation (250 epochs), overall and stratified by imaging modality and HT group. HI: haemorrhagic infarction; PH: parenchymal haematoma; Other: remaining HT types in \tableref{tab:httype}. Components are defined using 26-connectivity. Individual contributions may not sum to the displayed totals due to rounding.%
}{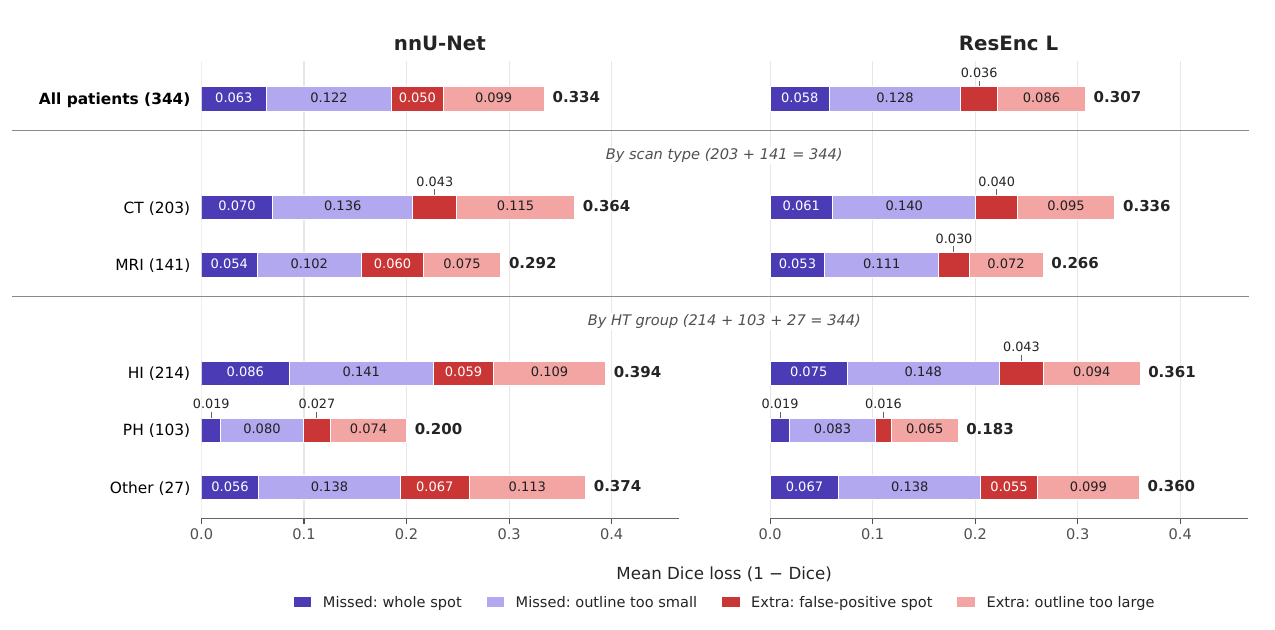}

Mean precision increased from 0.715 to 0.756, while sensitivity decreased from 0.692 to 0.686. Scans containing false-positive components decreased from 240 to 210, reflecting a reduction on MRI (100 to 63 of 141) despite an increase on CT (140 to 147 of 203), where Dice improvement primarily reflected reduced oversegmentation.

HI accounted for 62\% of patients but 73\% of nnU-Net Dice loss. ResEnc L improved mean Dice across all recorded HT types except rPH ($n = 6$), with the largest improvement for HI-1 (0.515 to 0.563; \tableref{tab:httype}). Cases with Dice below 0.5 decreased from 67 to 57, and zero-overlap cases from nine to eight, all classified as HI-1. Seven of the nine nnU-Net zero-overlap predictions were non-empty.

\begin{table}[htbp]
  \floatconts
    {tab:httype}%
    {\caption{%
      Patient-level Dice by HT type for nnU-Net and ResEnc L ($n = 344$; mean $\pm$ SD). rPH: remote parenchymal haematoma.%
    }}%
    {%
      \begin{tabular}{lccc}
        \toprule
        HT type         & Patients (CT / MRI)           & nnU-Net                & ResEnc L               \\
        \midrule
        HI-1            & \modalitysplit{111}{74}{37}   & \meanstd{0.515}{0.262} & \meanstd{0.563}{0.247} \\
        HI-2            & \modalitysplit{103}{53}{50}   & \meanstd{0.705}{0.169} & \meanstd{0.722}{0.160} \\
        PH-1            & \modalitysplit{67}{32}{35}    & \meanstd{0.779}{0.170} & \meanstd{0.798}{0.147} \\
        PH-2            & \modalitysplit{36}{23}{13}    & \meanstd{0.839}{0.072} & \meanstd{0.853}{0.061} \\
        Non-parenchymal & \modalitysplit{19}{17}{2}     & \meanstd{0.620}{0.169} & \meanstd{0.652}{0.143} \\
        rPH             & \modalitysplit{6}{3}{3}       & \meanstd{0.657}{0.118} & \meanstd{0.620}{0.143} \\
        Not recorded    & \modalitysplit{2}{1}{1}       & \meanstd{0.579}{0.076} & \meanstd{0.583}{0.057} \\
        \midrule
        All             & \modalitysplit{344}{203}{141} & \meanstd{0.666}{0.228} & \meanstd{0.693}{0.210} \\
        \bottomrule
      \end{tabular}%
    }
\end{table}

Restricting analysis to the 309 designated 24-hour acquisitions yielded a similar Dice improvement \inlinediffci{+0.026}{+0.019}{+0.034}, with HI-1 accounting for all zero-overlap predictions (seven for nnU-Net; six for ResEnc L).

Reference haemorrhage volume was positively associated with Dice overall (Spearman $\rho = 0.320$ for nnU-Net; 0.266 for ResEnc L) and within both modalities, although substantial variability remained among patients with similar volumes (Appendix~\ref{app:volume_dice}).

Component detection was similar between configurations, with approximately 80\% of reference components below \mL{0.1} missed and all 112 components of at least \mL{10} detected (\figureref{fig:component_detection}). For nnU-Net, detection increased from 20\% (215/1,064) below \mL{0.1} to 96\% (190/198) at 2--$<10$~mL. Detection was higher on MRI than CT for components of 0.1--$<0.5$~mL.

\midlfigure[\linewidth]{fig:component_detection}{%
  Component detection rates by reference component volume and imaging modality for both configurations. Detection requires at least one voxel of reference overlap. Error bars indicate 90\% patient-clustered percentile bootstrap confidence intervals (10,000 resamples). Component counts are shown below each volume interval. Intervals collapse at 100\% when all observed components are detected.%
}{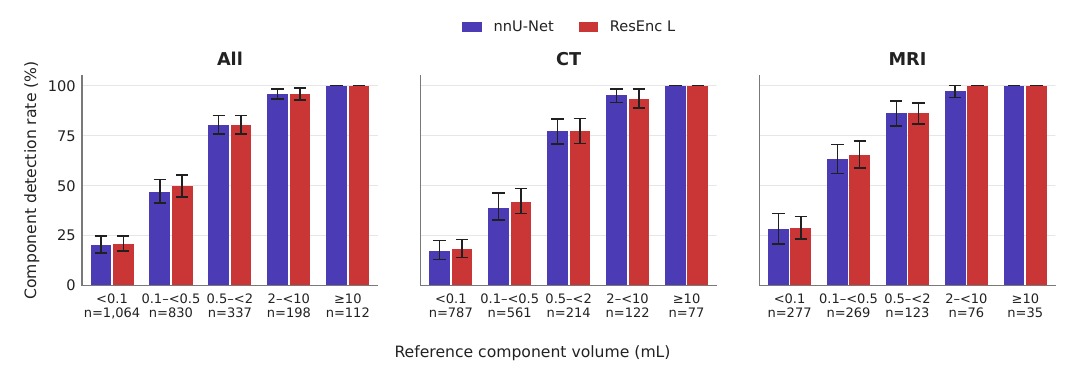}

In sequential regression models with subtype alone (Model~1), adding reference volume and modality (Model~2), and further adding component count, largest-component fraction and through-plane spacing (Model~3), HI-1 coefficients relative to PH-2 attenuated from $-0.325$ to $-0.159$ for nnU-Net (Model~3 hospital-clustered 95\% CI: $-0.240$ to $-0.078$) and from $-0.290$ to $-0.169$ for ResEnc L ($-0.249$ to $-0.088$). Greater log component count was associated with lower Dice in both configurations. Adjusted $R^2$ increased from 0.263 to 0.438 and from 0.242 to 0.407, respectively (Appendix~\ref{app:regression}).

\figureref{fig:study2qualitative} illustrates representative improvements and persistent failures with ResEnc L.

\midlfigure[0.9\linewidth]{fig:study2qualitative}{%
  Representative nnU-Net and ResEnc L predictions illustrating (a) reduced oversegmentation on CT, (b) reduced false-positive segmentation on MRI, (c) persistent HI-1 localization failure and (d) lower Dice with ResEnc L. White contours denote reference annotations, purple overlays denote nnU-Net predictions, red overlays denote ResEnc L predictions and yellow arrows highlight errors. Reference volumes and Dice scores correspond to the full 3D volumes. Scale bars represent \mm{10}.%
}{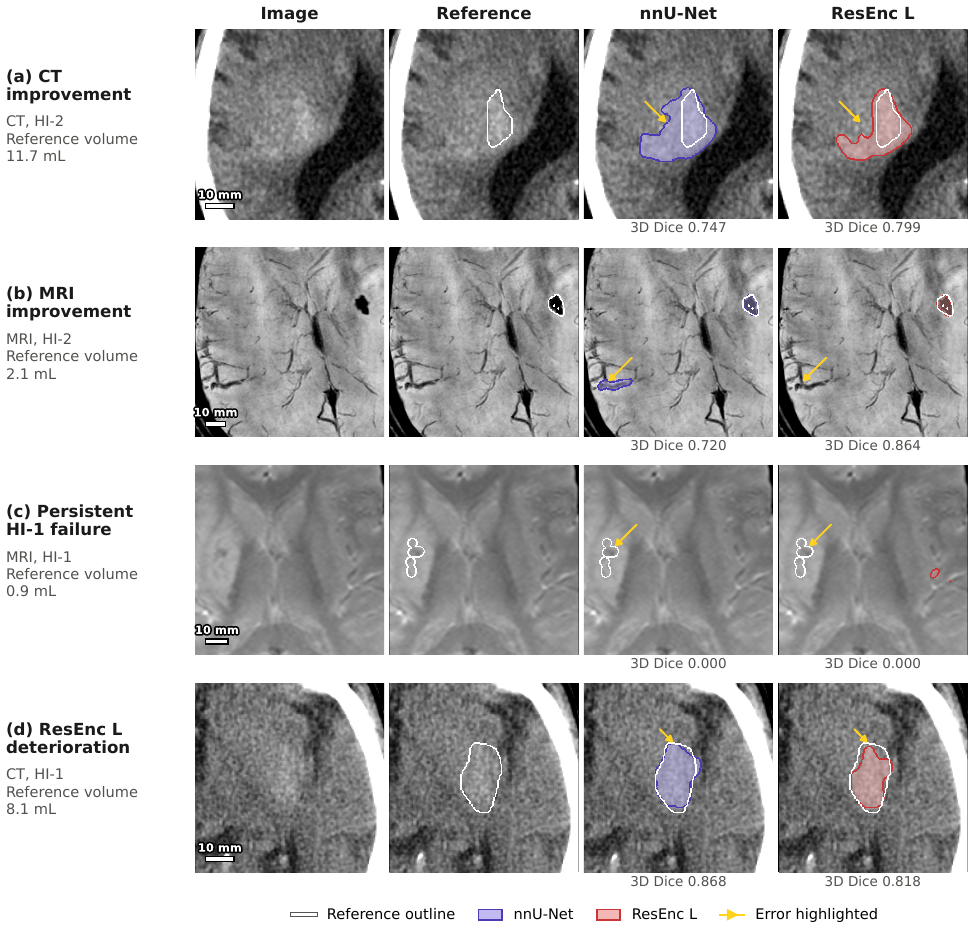}

Despite higher Dice, mean volume underestimation increased from 1.35 to \mL{2.20}, predominantly on CT (1.99 to \mL{3.15}). Geometric mean predicted-to-reference volume ratios decreased on CT (0.86 to 0.84) and MRI (0.96 to 0.87), while 95\% limits of agreement narrowed for both modalities (\figureref{fig:volume_agreement}).

\midlfigure[0.9\linewidth]{fig:volume_agreement}{%
  Log-transformed Bland--Altman analysis of haemorrhage volume agreement for (A) nnU-Net and (B) ResEnc L by imaging modality. Each point represents one patient. Solid, dash-dot and dashed lines indicate perfect agreement, geometric mean ratios and 95\% limits of agreement, respectively, shown separately for CT and MRI. Values below each panel give the number of patients, empty predictions excluded, and the geometric mean ratio (95\% limits of agreement) per modality.%
}{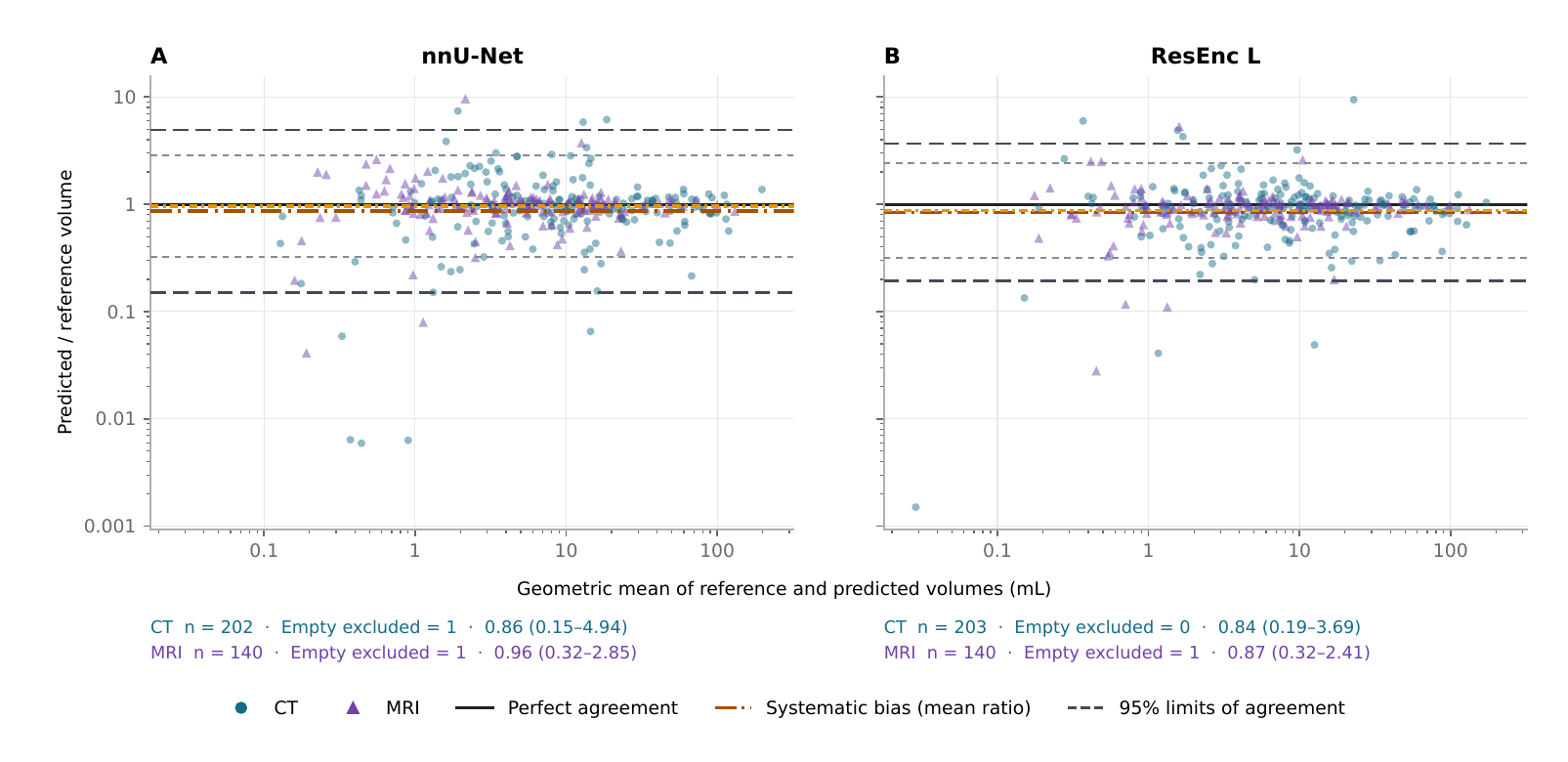}

Per-fold training times ranged from 1.2--2.4~h for nnU-Net and 3.5--8.8~h for ResEnc L, depending on the GPU used for training.

\subsection{Study 3: Scans from Hospitals Unseen in Training}

Under hospital-grouped internal--external cross-validation, mean Dice was \meanstd{0.667}{0.222} for nnU-Net and \meanstd{0.688}{0.217} for ResEnc L, representing changes of $+0.001$ and $-0.005$ from patient-level cross-validation, respectively. Both patient-level and hospital-clustered 95\% CIs for these changes included zero (Appendix~\ref{app:study3change}), although individual patient Dice changed with an SD of 0.068 (nnU-Net) and 0.067 (ResEnc L). ResEnc L achieved higher mean Dice across all five test folds, with a patient-weighted paired difference of $+0.021$ (90\% CI: $+0.013$ to $+0.029$; \figureref{fig:study3}).

\midlfigure[\linewidth]{fig:study3}{%
  Study 3: hospital-grouped internal--external cross-validation (250 epochs). (a) Geographical composition of the five held-out test folds. (b) Mean Dice for nnU-Net and ResEnc L. Training and test hospitals were mutually exclusive within each fold.%
}{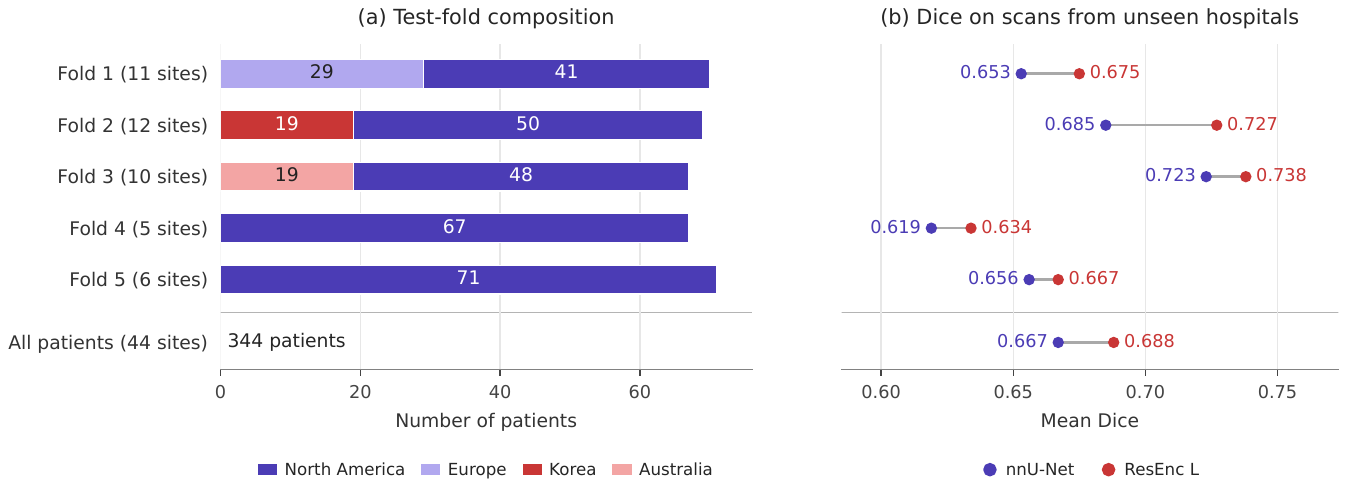}

ResEnc L achieved higher mean Dice in all four geographical regions, with both configurations achieving their highest mean Dice in Australia and lowest in Europe (\tableref{tab:study3}), where 25 of 29 patients underwent CT.

\begin{table}[htbp]
  \floatconts
    {tab:study3}%
    {\caption{%
      Study 3: patient-level Dice by geographical region under hospital-grouped internal--external cross-validation (344 patients, 44 hospitals; mean $\pm$ SD).%
    }}%
    {%
      \begin{tabular}{lcccc}
        \toprule
        Region        & \stackcell{Patients}{(CT / MRI)} & Hospitals & nnU-Net                & ResEnc L               \\
        \midrule
        Europe        & \modalitysplit{29}{25}{4}        & 8         & \meanstd{0.603}{0.238} & \meanstd{0.617}{0.257} \\
        Korea         & \modalitysplit{19}{6}{13}        & 4         & \meanstd{0.631}{0.284} & \meanstd{0.667}{0.262} \\
        Australia     & \modalitysplit{19}{5}{14}        & 2         & \meanstd{0.764}{0.179} & \meanstd{0.781}{0.181} \\
        North America & \modalitysplit{277}{167}{110}    & 30        & \meanstd{0.670}{0.217} & \meanstd{0.690}{0.209} \\
        \midrule
        All           & \modalitysplit{344}{203}{141}    & 44        & \meanstd{0.667}{0.222} & \meanstd{0.688}{0.217} \\
        \bottomrule
      \end{tabular}%
    }
\end{table}

Compared with the remaining cohort, Australia had higher proportions of MRI scans (74\% vs.\ 39\%) and parenchymal haematomas (47\% vs.\ 29\%), larger median haemorrhage volumes (7.5 vs.\ \mL{6.3}) and fewer reference components (median two vs.\ three). In an exploratory post hoc analysis of Study~2 nnU-Net predictions, each Australian patient's Dice was compared with the mean Dice of non-Australian patients sharing the same modality and HT type. Australia's mean Dice advantage over the remaining cohort decreased from $+0.105$ (unmatched) to $+0.038$ (matched) (90\% bootstrap CI: $-0.016$ to $+0.085$), with the interval conditional on estimated group means and without accounting for hospital-level dependence.

Hospital-weighted mean Dice was 0.663 for nnU-Net and 0.686 for ResEnc L ($+0.023$; 90\% hospital-clustered bootstrap CI: $+0.015$ to $+0.032$). ResEnc L achieved higher mean Dice at 33 of 44 hospitals, although 16 hospitals contributed fewer than five patients.

As in Study~2, ResEnc L achieved higher mean precision than nnU-Net (0.758 vs.\ 0.715) but lower mean sensitivity (0.679 vs.\ 0.690). ResEnc L also showed greater mean volume underestimation (2.41 vs.\ \mL{1.50}) but lower mean and median absolute volume errors (4.08 vs.\ \mL{4.49} and 1.05 vs.\ \mL{1.38}, respectively). Dice-loss profiles remained similar between evaluation schemes, with ResEnc L exhibiting lower false-positive contributions but slightly greater undersegmentation (Appendix~\ref{app:study3loss}). Zero-overlap predictions occurred in nine nnU-Net and eight ResEnc L cases, all HI-1 except one nnU-Net PH-1 case.


\section{Discussion}

Within ESCAPE-NA1, segmentation performance depended more on haemorrhage characteristics than on hospital separation: holding out scans from certain hospitals changed mean Dice by less than 0.01, whereas HI-1 and small components accounted for the most severe failures. ResEnc L improved Dice primarily through reduced false-positive segmentation, with little change in small-component detection and greater systematic volume underestimation.

\subsection{Factors Influencing Segmentation Performance}

The volume--Dice association (Appendix~\ref{app:volume_dice}) may partly reflect Dice's greater sensitivity to absolute errors in small lesions, while variability at comparable volumes suggests additional influences such as morphology, spatial distribution and conspicuity. The persistent negative HI-1 coefficient relative to PH-2 after adjustment and the association between greater component count and lower Dice suggest that volume alone does not explain the poorer performance on HI-1. However, model diagnostics and differing subtype volume distributions limit interpretation.

High patient-level Dice may conceal missed small components when larger components dominate haemorrhage volume, whereas similar misses can substantially reduce Dice in patients with low haemorrhage burden (\figureref{fig:component_detection}). The small, dispersed and ill-defined nature of petechial haemorrhages may partly explain the poorer performance on HI, particularly HI-1. However, HI-1 is the mildest form of HT, with uncertain prognostic significance, potentially reducing the clinical implications of its poorer segmentation performance \citep{ospel2021}. Nearly half of delineation errors lay within \mm{1} of the reference boundary, approximately two in-plane voxels, a scale at which single-annotator reference uncertainty is likely to contribute.

Greater haemorrhage conspicuity on susceptibility-sensitive MRI may partly explain its higher Dice, while partial-volume effects and limited tissue contrast may hinder CT detection. However, susceptibility blooming may alter apparent haemorrhage extent, and differences in haemorrhage characteristics, acquisitions and patient composition prevent attributing the performance gap solely to modality.

\subsection{Segmentation Error Trade-offs Beyond Dice}

The exploratory screening showed limited performance differences between configurations after 1,000 epochs. ResEnc L's reduced false-positive segmentation, higher precision, lower sensitivity and similar component detection rates suggest more conservative segmentation, which may partly reflect configuration differences beyond the encoder, including larger patches and per-sample rather than batch Dice (Appendix~\ref{app:configurations}). Its mean Dice improvement ($+0.027$) exceeded the difference between two nnU-Net training runs ($-0.004$), and ResEnc L achieved higher mean Dice in all ten test folds across both evaluation schemes. In contrast, its lower sensitivity ($-0.006$) was smaller than the sensitivity difference between nnU-Net runs ($-0.012$) and may reflect training variability.

Despite greater systematic volume underestimation, ResEnc L exhibited narrower limits of agreement in Study~2 (\figureref{fig:volume_agreement}) and lower absolute volume errors in Study~3. Improved spatial overlap therefore does not necessarily reduce volume bias, and wide limits of agreement indicate substantial individual measurement uncertainty.

Fewer false-positive components may reduce annotation corrections, whereas missed components require independent identification and outlining. The preferred error profile depends on the clinical application, and ResEnc L's modest Dice improvement should be weighed against its greater observed training cost.

\subsection{Generalization and Clinical Translation}

Small changes in mean Dice and similar error profiles under hospital-grouped internal--external cross-validation suggest limited sensitivity to hospital separation within ESCAPE-NA1, without establishing equivalence or independent external generalization. However, aggregate stability concealed individual performance variability. ResEnc L's advantage under both patient and hospital weighting suggests that its improvement was not driven solely by hospitals contributing more patients, while its conservative error profile persisted at unseen hospitals.

Australia's attenuated Dice advantage after accounting for modality and HT type suggests an influence of cohort composition. Australian MRI scans had thinner slices (median 3.4 vs.\ \mm{5.0}), mostly at 1.5~T. Regional differences in MRI appearance may also have contributed to Australia's higher performance. These observations remain exploratory given the small Australian sample (19 patients, two hospitals). Training-set composition and stochastic variability prevent attributing performance changes solely to hospital separation.

Institutional generalization does not guarantee individual segmentation reliability. Persistent failures support expert-supervised annotation assistance rather than standalone clinical use, with particular attention to missed components. Clinical utility requires prospective evaluation of annotation time, correction burden and volume measurement accuracy.

\subsection{Limitations and Future Directions}

Despite its multicentre composition, the single-trial cohort requires independent external validation. Small hospital samples limit institution-specific estimates, inter-observer annotation variability was not quantified, and the absence of haemorrhage-negative patients limits conclusions regarding automated screening.

Selecting ResEnc L on a fold included in subsequent cross-validation introduced potential selection bias. Neither the remaining configurations nor extended training were evaluated across all five folds. Component detection required any spatial overlap, irrespective of delineation accuracy. Bootstrap CIs quantify sampling uncertainty conditional on evaluated predictions rather than retraining variability, which was assessed only for nnU-Net on a single fold.

Future work should prioritize small-component detection and delineation, particularly in HI-1, through component-aware objectives and improved representation of small haemorrhages during training. Uncertainty estimation and multi-observer studies could help identify unreliable predictions and characterize reference annotation variability, respectively.

\section{Conclusion}

Across heterogeneous CT and MRI acquisitions from 344 patients at 44 hospitals in eight countries, both configurations maintained similar aggregate performance under patient-level and hospital-grouped internal--external cross-validation, suggesting that haemorrhage characteristics rather than hospital separation limited performance within this cohort. ResEnc L consistently improved Dice over nnU-Net, primarily through reduced false-positive segmentation, with little change in small-component detection. Persistent HI-1 failures, greater systematic volume underestimation with ResEnc L and substantial individual variability in volume estimation highlight limitations beyond Dice. These findings motivate further investigation of expert-supervised HT annotation assistance, prioritizing small-component detection, reliable volume estimation and independent external validation.

\midlacknowledgments{The authors thank the ESCAPE-NA1 investigators, participating clinical centres and patients for their contributions to the trial. The authors also acknowledge the University of Calgary's Advanced Research Computing (ARC) resources used for the computational experiments.}


\bibliography{references}

\appendix


\raggedbottom
\setlength{\textfloatsep}{5pt plus 1pt minus 1pt}
\setlength{\intextsep}{5pt plus 1pt minus 1pt}
\setlength{\floatsep}{5pt plus 1pt minus 1pt}
\setlength{\tablerowgap}{1pt}

\newcommand{\appendixfigure}[4][\linewidth]{%
  \begin{figure}[H]
    \floatconts
      {#2}%
      {\caption{#3}}%
      {\includegraphics[width=#1,height=0.52\textheight,keepaspectratio]{#4}}
  \end{figure}%
}

\clearpage
\section{Supplementary Methodological Details}
\label{app:suppmethods}

\subsection{Data Availability}

The ESCAPE-NA1 clinical trial data are subject to restricted access and are not publicly available.


\subsection{Segmentation Configurations}
\label{app:configurations}

\begin{table}[H]
  \floatconts
    {tab:networkconfig}%
    {\caption{%
      Segmentation configurations. Patch dimensions (voxels) correspond to Study~1 and varied by configuration and round in Studies~2 and~3. Batch size was two throughout. Batch Dice: Dice loss computed over the whole batch rather than per sample.%
    }}%
    {%
      \setlength{\tabcolsep}{4pt}
      \begin{tabular}{lccccc}
        \toprule
        Configuration & nnU-Net & ResEnc L & ResEnc XL & \stackcell{Attention}{U-Net} & MedNeXt-L \\
        \midrule
        Parameters (M)
          & 30.7 & 140.8 & 140.8 & 30.6 & 61.8 \\
        Patch size
          & $32{\times}256{\times}224$
          & $40{\times}320{\times}320$
          & $56{\times}384{\times}384$
          & $32{\times}256{\times}224$
          & $32{\times}256{\times}224$ \\
        Batch Dice
          & Yes & No & No & Yes & Yes \\
        Optimizer
          & SGD & SGD & SGD & SGD & AdamW \\
        Initial LR
          & 0.01 & 0.01 & 0.01 & 0.01 & 0.001 \\
        Deep supervision
          & Yes & Yes & Yes & No & Yes \\
        \bottomrule
      \end{tabular}%
    }
\end{table}


\subsection{Additional Evaluation Details}
\label{app:evaluation}

In Study~2, precision estimates included 342 patients for nnU-Net and 343 for ResEnc L. Contributions to lost Dice were calculated per patient before averaging.

Delineation distances were measured to the reference mask exterior for undersegmented voxels and to the reference foreground for oversegmented voxels. Errors were grouped by in-plane distance ($\leq 1$, $>1$--2 and $>2$~mm), with slices containing haemorrhage in only one mask treated separately. Contributions were normalized by $|R|+|P|$ and averaged across patients.

Component detection required at least one overlapping voxel without a minimum size threshold. Reference component volume intervals were $<0.1$, 0.1--$<0.5$, 0.5--$<2$, 2--$<10$ and $\geq 10$~mL.

Signed and absolute volume errors were calculated as $V_P-V_R$ and $|V_P-V_R|$, respectively. Log-transformed Bland--Altman analysis used $d_i=\ln(V_{P,i}/V_{R,i})$, with geometric mean ratios $\exp(\bar{d})$ and 95\% limits of agreement $\exp(\bar{d}\pm1.96s_d)$, assuming approximate normality and constant spread of log ratios. Ratios were plotted against $\sqrt{V_PV_R}$. Empty predictions were excluded only from the logarithmic analysis.


\clearpage
\section{Supplementary Results for Study 1}
\label{app:study1}

\appendixfigure[0.85\linewidth]{fig:study1epochs}{%
  Study 1: mean Dice at 250 and 1,000 epochs on fold 1 (69 patients). Connecting lines do not represent learning curves.%
}{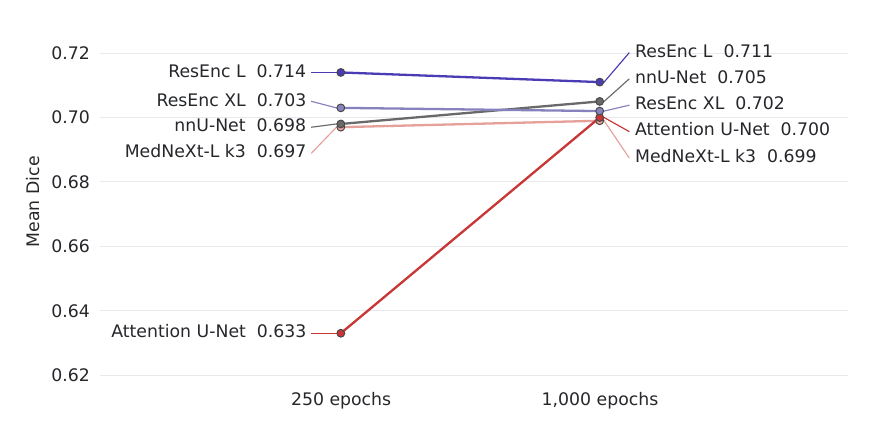}


\section{Supplementary Results for Study 2}
\label{app:study2}


\subsection{Paired Dice Differences}
\label{app:study2dice}

\appendixfigure[0.85\linewidth]{fig:study2}{%
  Paired mean Dice differences between ResEnc L and nnU-Net across five test folds and all 344 patients. Error bars represent 90\% patient-level percentile bootstrap CIs. Positive values favour ResEnc L.%
}{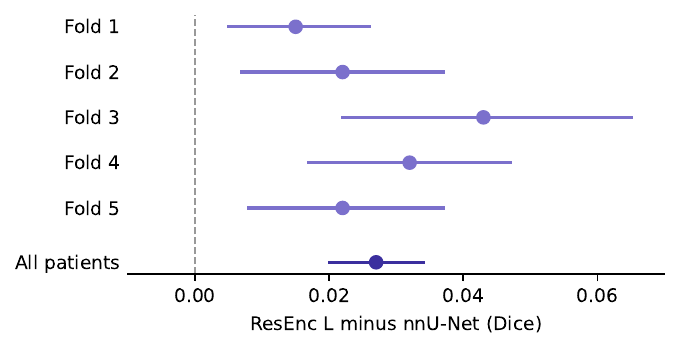}


\clearpage
\subsection{Representative Segmentation Errors}
\label{app:suppfigures}

\appendixfigure[\linewidth]{fig:baselinequalitative}{%
  Representative nnU-Net segmentation errors under patient-level five-fold cross-validation (250 epochs): (a) missed component, (b) undersegmentation, (c) false-positive component and (d) oversegmentation. White contours denote references, purple overlays denote predictions. Volumes and Dice correspond to full 3D volumes. Scale bars: \mm{10}.%
}{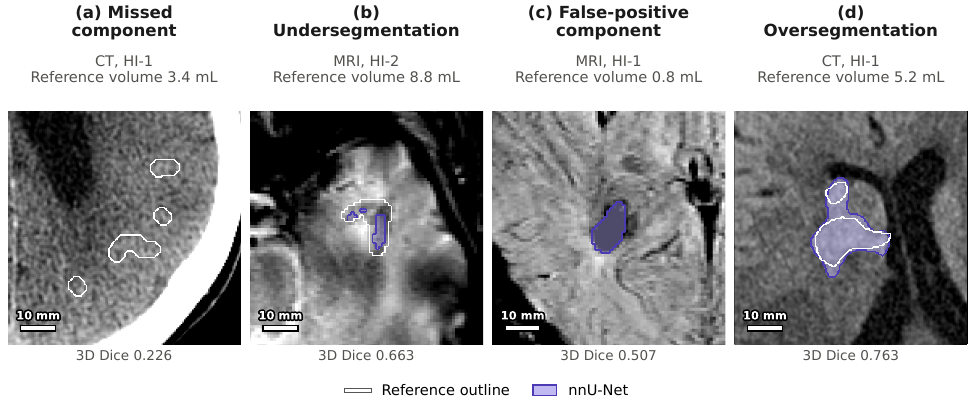}


\subsection{Association Between Haemorrhage Volume and Dice}
\label{app:volume_dice}

\appendixfigure[\linewidth]{fig:volume_dice}{%
  Association between reference haemorrhage volume and patient-level Dice. Points represent individual patients, solid lines represent locally weighted smooths, and $\rho$ denotes Spearman's rank correlation coefficient. Volume is displayed on a logarithmic scale.%
}{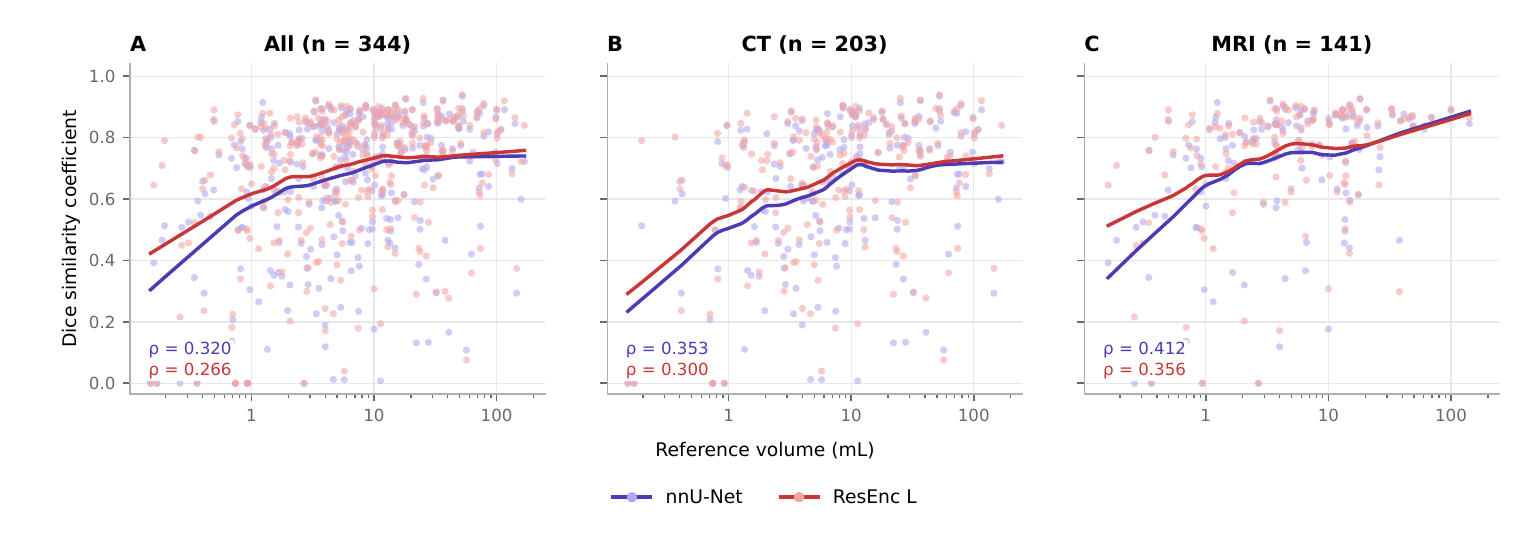}


\clearpage
\subsection{Exploratory Regression Results}
\label{app:regression}

Exploratory linear regressions of Study~2 Dice were fitted per configuration for the four main HT subtypes (317 patients, 42 hospitals), retaining zero-Dice patients. Model~1 included subtype (PH-2 reference); Model~2 added log reference volume and modality; Model~3 added log component count, largest-component fraction and through-plane spacing.

Hospital-clustered 95\% CIs used a $t$ distribution (41 degrees of freedom). Adjusted $R^2$, variance inflation factors (VIFs) and model diagnostics were assessed. Maximum VIFs for Models~1--3 were 2.654, 3.952 and 4.245. Heteroscedasticity and residual-normality tests were significant across models, and RESET tests were significant for Model~3. These findings and differing subtype volume distributions warrant caution; the regressions do not support causal interpretation.

\begin{table}[H]
  \floatconts
    {tab:htdesc}%
    {\caption{Descriptive characteristics by HT subtype. Values are median (IQR).}}%
    {%
      \setlength{\tabcolsep}{4pt}
      \begin{tabular}{lcccc}
        \toprule
        Metric & HI-1 & HI-2 & PH-1 & PH-2 \\
        \midrule
        Volume (mL)
          & \stackcell{2.690}{(0.955--8.032)}
          & \stackcell{6.319}{(3.133--14.418)}
          & \stackcell{10.278}{(5.181--17.933)}
          & \stackcell{48.743}{(22.895--98.150)} \\
        \addlinespace[\tablerowgap]
        Component count
          & \stackcell{3}{(2--7.5)}
          & \stackcell{4}{(2--8)}
          & \stackcell{3}{(2--5.5)}
          & \stackcell{3}{(2--8.5)} \\
        \addlinespace[\tablerowgap]
        \stackcell{Largest-component}{fraction}
          & \stackcell{0.811}{(0.571--0.987)}
          & \stackcell{0.862}{(0.560--0.990)}
          & \stackcell{0.916}{(0.768--0.998)}
          & \stackcell{0.993}{(0.941--0.999)} \\
        \bottomrule
      \end{tabular}%
    }
\end{table}


\begin{table}[H]
  \floatconts
    {tab:regcoef}%
    {\caption{%
      Exploratory regression coefficients $\beta$ [hospital-clustered 95\% CI] for patient-level Dice ($n=317$, 42 hospitals). PH-2 is the reference subtype; M1--M3 denote sequential adjustment models.%
    }}%
    {%
      \setlength{\tabcolsep}{3pt}
      \renewcommand{\diffci}[3]{\stackcell{$#1$}{$[#2,\,#3]$}}
      \begin{tabular}{@{}lccc@{}}
        \toprule
        \multicolumn{4}{l}{\textbf{(a) nnU-Net}} \\
        \midrule
        Predictor & M1 & M2 & M3 \\
        \midrule
        HI-1 vs PH-2
          & \diffci{-0.325}{-0.388}{-0.261}
          & \diffci{-0.261}{-0.326}{-0.196}
          & \diffci{-0.159}{-0.240}{-0.078} \\
        HI-2 vs PH-2
          & \diffci{-0.135}{-0.180}{-0.090}
          & \diffci{-0.099}{-0.163}{-0.035}
          & \diffci{-0.019}{-0.078}{0.041} \\
        PH-1 vs PH-2
          & \diffci{-0.060}{-0.104}{-0.017}
          & \diffci{-0.037}{-0.079}{0.006}
          & \diffci{0.003}{-0.040}{0.045} \\
        MRI vs CT
          & --
          & \diffci{0.067}{0.019}{0.115}
          & \diffci{0.077}{0.028}{0.126} \\
        Log volume
          & --
          & \diffci{0.023}{-0.001}{0.046}
          & \diffci{0.048}{0.016}{0.080} \\
        Log component count
          & --
          & --
          & \diffci{-0.060}{-0.088}{-0.031} \\
        Largest-component fraction
          & --
          & --
          & \diffci{0.181}{0.011}{0.351} \\
        Through-plane spacing (mm)
          & --
          & --
          & \diffci{-0.002}{-0.015}{0.011} \\
        \midrule
        Adjusted $R^2$
          & 0.263 & 0.282 & 0.438 \\
        \midrule
        \addlinespace[1pt]
        \multicolumn{4}{l}{\textbf{(b) ResEnc L}} \\
        \midrule
        Predictor & M1 & M2 & M3 \\
        \midrule
        HI-1 vs PH-2
          & \diffci{-0.290}{-0.344}{-0.237}
          & \diffci{-0.261}{-0.332}{-0.190}
          & \diffci{-0.169}{-0.249}{-0.088} \\
        HI-2 vs PH-2
          & \diffci{-0.131}{-0.170}{-0.091}
          & \diffci{-0.119}{-0.181}{-0.057}
          & \diffci{-0.046}{-0.104}{0.013} \\
        PH-1 vs PH-2
          & \diffci{-0.055}{-0.090}{-0.020}
          & \diffci{-0.050}{-0.091}{-0.009}
          & \diffci{-0.014}{-0.054}{0.027} \\
        MRI vs CT
          & --
          & \diffci{0.061}{0.017}{0.106}
          & \diffci{0.070}{0.022}{0.118} \\
        Log volume
          & --
          & \diffci{0.010}{-0.013}{0.033}
          & \diffci{0.032}{0.003}{0.062} \\
        Log component count
          & --
          & --
          & \diffci{-0.051}{-0.077}{-0.026} \\
        Largest-component fraction
          & --
          & --
          & \diffci{0.176}{0.002}{0.350} \\
        Through-plane spacing (mm)
          & --
          & --
          & \diffci{-0.001}{-0.014}{0.011} \\
        \midrule
        Adjusted $R^2$
          & 0.242 & 0.256 & 0.407 \\
        \bottomrule
      \end{tabular}%
    }
\end{table}


\clearpage
\section{Supplementary Results for Study 3}
\label{app:study3}


\subsection{Performance Changes Between Evaluation Schemes}
\label{app:study3change}

\begin{table}[H]
  \floatconts
    {tab:study3change}%
    {\caption{%
      Paired patient-level Dice changes between evaluation schemes (Study~3 minus Study~2; 344 patients, 44 hospitals). Intervals are 95\% bootstrap CIs.%
    }}%
    {%
      \begin{tabular}{lcc}
        \toprule
        Metric & nnU-Net & ResEnc L \\
        \midrule
        Mean change
          & $+0.001$ & $-0.005$ \\
        Median change
          & $-0.002$ & 0.000 \\
        SD
          & 0.068 & 0.067 \\
        IQR
          & $-0.018$ to $+0.011$ & $-0.014$ to $+0.012$ \\
        Patient-bootstrap 95\% CI
          & $-0.006$ to $+0.009$ & $-0.012$ to $+0.003$ \\
        Hospital-clustered 95\% CI
          & $-0.007$ to $+0.009$ & $-0.010$ to $+0.001$ \\
        Equal-weight mean change across hospitals
          & $+0.001$ & $-0.006$ \\
        Hospitals with lower Study~3 mean
          & 28/44 & 24/44 \\
        Hospitals with change $<-0.05$
          & 1 & 3 \\
        Hospitals with change $<-0.10$
          & 0 & 0 \\
        Improved / deteriorated / unchanged patients
          & 141 / 196 / 7 & 165 / 172 / 7 \\
        \bottomrule
      \end{tabular}%
    }
\end{table}


\subsection{Lost Dice Decomposition}
\label{app:study3loss}

\begin{table}[H]
  \floatconts
    {tab:study3loss}%
    {\caption{%
      Mean patient-level components of lost Dice in Studies~2 and~3. Contributions may not sum to the displayed totals due to rounding.%
    }}%
    {%
      \begin{tabular}{lcccc}
        \toprule
        Component & nnU-Net S2 & nnU-Net S3 & ResEnc L S2 & ResEnc L S3 \\
        \midrule
        Missed components
          & 0.063 & 0.061 & 0.058 & 0.059 \\
        Undersegmentation
          & 0.122 & 0.124 & 0.128 & 0.132 \\
        False-positive components
          & 0.050 & 0.049 & 0.036 & 0.033 \\
        Oversegmentation
          & 0.099 & 0.098 & 0.086 & 0.089 \\
        \midrule
        Total lost Dice
          & 0.334 & 0.333 & 0.307 & 0.312 \\
        \bottomrule
      \end{tabular}%
    }
\end{table}

\end{document}